\documentclass[aps,prd,twocolumn,superscriptaddress,nofootinbib,floatfix,raggedbottom]{revtex4-2}

\RequirePackage{graphicx}
\RequirePackage[colorlinks,citecolor=blue,urlcolor=blue,linkcolor=blue]{hyperref}
\usepackage{amssymb}
\usepackage{amsmath}
\usepackage{slashed}
\usepackage{bm}
\usepackage[T1]{fontenc}
\usepackage{lmodern}
\usepackage{booktabs}
\usepackage{placeins}
\usepackage{microtype}

\begin{document}

\title{Neutron--hidden neutron mixing in a string model:
an instanton estimate for a compactification scale above the GUT scale}
\author{Micha\"el Sarrazin}
\affiliation{Universit\'e Marie et Louis Pasteur, CNRS, Institut UTINAM (UMR 6213),
\'Equipe de Physique Th\'eorique, F-25000 Besan\c{c}on, France}
\email{michael.sarrazin@ac-besancon.fr}

\begin{abstract}
Searches for neutron conversion into a hidden sector already constrain matter 
mixing in braneworld models. Previously estimated outside string theory, the 
elementary interbrane coupling $g$ is estimated here within the framework of 
the Type IIB model proposed in [M.~Sarrazin, Eur.\ Phys.\ J.~C \textbf{86}, 1456 (2026)], 
where mixing can arise from a D-brane instanton and is exponentially suppressed 
as the wrapped internal four-volume increases. For an illustrative geometry with a compactification scale above the
grand unification scale, we find that, under our reference assumptions
on the neutron coupling and gauge background, the estimated neutron--hidden neutron mixing lies
within a factor of a few of the sensitivity reached by the STEREO
neutron regeneration search. We identify the region of parameter space
where such searches could probe the mixing.
\end{abstract}

\maketitle

\section{Introduction}

Braneworld scenarios arise in many models with extra
dimensions~\cite{Rubakov2001}. Such higher-dimensional settings
provide a framework for grand unified theories (GUTs), including
models with domain-wall branes~\cite{DaviesGeorgeVolkas2008}, and
play a central role in string-theoretic approaches to the unification
of gauge interactions and gravity~\cite{IbanezUrangaBook}. Of particular interest here is
the possibility that our visible Universe occupies one brane while a
hidden sector resides on another. Depending on the model, braneworld
scenarios may address the hierarchy problem~\cite{Rubakov2001} or
offer explanations for dark
matter~\cite{ArkaniHamedDimopoulosDvali2003,HalversonLangacker2018}
or dark energy~\cite{MaartensKoyama2010}.

A many-brane universe also has consequences for particle physics, since
visible states, i.e., Standard Model particles on our brane, can mix with
hidden states, their counterparts on a hidden brane. The
two-brane--noncommutative two-sheeted spacetime (TBTS) correspondence
describes this mixing in a model-independent way \cite%
{Petit2005,Sarrazin2010,Stasser2019,Stasser2020,Sarrazin2026}. At energies
well below the brane energy scale (related to the effective brane thickness)
or the relevant compactification scales, the localized fermionic sectors of
suitable two-brane models can be represented by a Dirac doublet on $%
M_{4}\times Z_{2}$, a two-sheeted spacetime in the sense of noncommutative
geometry~\cite{ConnesLott1990}, with a specific off-diagonal pseudoscalar
coupling $ig\gamma ^{5}$. Following early two-sheeted formulations~\cite%
{Petit2005}, this correspondence was established for braneworlds described
by domain walls or other topological defects~\cite%
{Sarrazin2010,Stasser2019,Stasser2020}. The coupling $g$ encodes the
microscopic extra-dimensional physics and can be probed in the laboratory as
a neutron can convert into a hidden neutron and vice versa. This leads to
neutron disappearance and, behind a shielding wall, to neutron regeneration~%
\cite{Sarrazin2015}. Searches for these processes have used ultracold
neutrons~\cite{Sarrazin2012}. Reactor-based searches include an
earlier experiment~\cite{Sarrazin2016} and the MURMUR and STEREO
experiments~\cite{Stasser2021,STEREO2022}. Through their sensitivity to interbrane mixing,
low-energy neutron experiments could thus probe the physics of extra
dimensions even when the compactification scale lies far beyond the direct
reach of colliders~\cite{Stasser2019,Stasser2020}. These experiments are part of a broader effort to search for neutron
mixing with hidden states, including mirror neutrons. This effort also
includes magnetic-field searches for ultracold-neutron disappearance~\cite{Ban2023,AyresMirror2026,Brenot2026,AyresSplitting2026}
and for cold-neutron regeneration behind an absorber~\cite{Broussard2022}.

This motivates extending the TBTS correspondence to string theory. In a
recent work~\cite{Sarrazin2026}, we showed under which conditions a local
Type IIB D3--D7--D3/E3 configuration can realize it, outlined a
model-building roadmap toward its compact embedding, and derived a formal
expression for the coupling $g$. Whether all the required E3 instanton ingredients can coexist with two
independent massive D3--D7 matter sectors at separated endpoints in a
single configuration remains, however, an open question. A complete
evaluation of $g$ would require constructing an explicit compactification
realizing this configuration and computing the instanton contribution in
that geometry, a task well beyond the scope of the present work. Such a
construction would involve determining the topology of the compactification
and its wrapped cycles, obtaining a gauge and matter content compatible
with the Standard Model, and identifying a vacuum in which the required
instanton configuration is realized~\cite{Sarrazin2026}. 
Nevertheless, the classical instanton action, set by the E3-brane tension
and the volume wrapped by the instanton, controls the leading exponential
dependence of $g$. Here, we use this dependence to
estimate the magnitude of the elementary coupling $g$ in terms of the
wrapped volume and the string parameters, under explicit assumptions about
the prefactor multiplying the instanton exponential. We then examine under what assumptions on the neutron coupling
and the gauge background this estimate falls within the sensitivity range of
neutron regeneration experiments. In the following, section~\ref{sec:framework} summarizes the local Type IIB construction
and the derivation of the elementary interbrane coupling $g$ given in
Ref.~\cite{Sarrazin2026}. Section~\ref{sec:e3-action}
defines the instanton action and its geometric dependence. Section~\ref%
{sec:benchmark} estimates the coupling for a flat toroidal geometry and
discusses its sensitivity to the internal volume. Section~\ref{sec:neutrons}
relates the elementary coupling to the neutron transition and maps the
STEREO bound onto the string parameters, before we conclude.

\section{From E3 instanton to coupling constant $g$}

\label{sec:framework}

In this section, we summarize the local Type IIB construction of Ref.~\cite{Sarrazin2026},
the conditions under which the E3 instanton can induce interbrane mixing,
and the resulting expression for $g$ used in our estimate. 

The local configuration contains two spacetime-filling D3-branes,
D3$_+$ and D3$_-$, and a common D7-brane. As in intersecting D-brane constructions of the Standard Model~\cite%
{IbanezMarchesanoRabadan2001,IbanezUrangaBook}, open strings
connecting branes give rise to charged matter. Here each matter string
stretches from one of the D3-branes to the D7. Its D3 endpoint (D3$_+$ or D3$%
_-$) identifies the visible or hidden sector, while its orientation
determines the sign of its charge under the common D7 $U(1)$. In each sector 
$s=\pm$, the two string orientations give the chiral superfields $Q_s$ and $%
\widetilde{Q}_s$. Denoting their left-handed Weyl fermions by $q_s$ and $%
\widetilde{q}_s$, respectively, we form the Dirac spinor $\psi_s=(q_s,%
\widetilde{q}_s^\dagger)^T$. The brane label $s$ distinguishes the visible
fermion $\psi_+$ from its hidden counterpart $\psi_-$. The two D3-branes lie
at equal transverse distances from the D7, so the fermions in the two
sectors have equal masses in the local model~\cite%
{Sarrazin2026,KarchKatz2002}.

For the matter content of the local model, the chiral bilinear $Q_+%
\widetilde{Q}_-$ is forbidden in perturbation theory. D-brane instantons can
generate such terms when the full instanton amplitude satisfies the gauge
selection rules associated with the D3- and D7-brane $U(1)$ symmetries~\cite{BCW2007,IbanezUranga2007,Florea2007,BCKW}. In the
local configuration considered here, the E3 instanton is a Euclidean
D3-brane that wraps four internal directions and is localized in
four-dimensional spacetime. Its wrapped surface contains both D3 positions
and intersects the D7 along a curve.

\begin{figure}[tb]
\centering
\includegraphics[width=0.90\columnwidth]{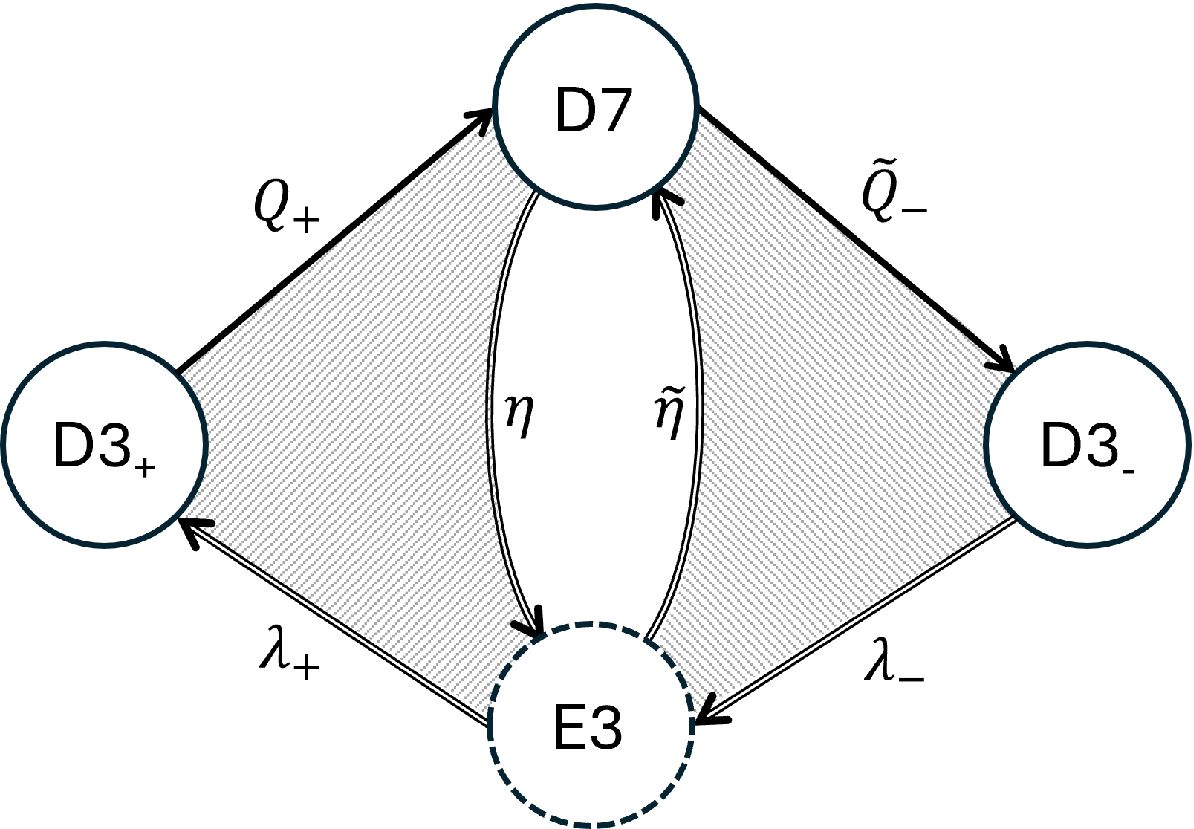}
\caption{Disk amplitudes involving charged fermionic zero modes of the same
E3 instanton. The two couplings assume the projected charged
zero-mode spectrum used in the proposed mechanism for generating
the bilinear $Q_{+}\widetilde{Q}_{-}$. The left and right hatched
regions represent the disk worldsheets with boundary insertions
$(\lambda_{+},Q_{+},\eta)$ and
$(\widetilde{\eta},\widetilde{Q}_{-},\lambda_{-})$, respectively.
The closed paths identify the open-string sectors along each disk
boundary, and the arrows indicate their orientations. The disk
areas depend on the internal geometry.}
\label{fig:charged-disks}
\end{figure}

Figure~\ref{fig:charged-disks} shows the two disks\footnote{The disks are the tree-level 
open-string worldsheets with boundary segments on the participating branes.} associated with a
single E3 instanton. The charged fermionic zero modes are open-string
modes connecting the E3 to the D3 branes ($\lambda_+$ and
$\lambda_-$) or to the D7 brane ($\eta$ and $\widetilde{\eta}$).
The two disk amplitudes give the couplings
$c_+\lambda_+ Q_+\eta$ and
$c_-\widetilde{\eta}\,\widetilde{Q}_-\lambda_-$.
If both amplitudes are nonzero, integration over these four charged
modes selects the chiral bilinear $c_+c_-Q_+\widetilde{Q}_-$, which enters the instanton-induced superpotential.

Such a superpotential contribution also requires the two universal neutral
fermionic zero modes of the E3--E3 sector. Any additional fermionic
zero mode must be lifted or saturated by an interaction for the
contribution to be nonzero~\cite{Sarrazin2026,BCKW}.
This condition is relevant for the toroidal divisor considered in
Sec.~\ref{sec:benchmark}, which admits additional neutral zero modes.

When these conditions are met, the resulting superpotential term induces
mixing between the visible and hidden Dirac fermions. In the conventions of
Ref.~\cite{Sarrazin2026}, the pseudoscalar component of this mixing takes
the form $i g\,\overline{\psi}_+\gamma^5\psi_-+\mathrm{h.c.}$

For a single dominant E3 instanton, the physical pseudoscalar coupling
between the two fermion sectors takes the form~\cite{Sarrazin2026} 
\begin{equation}
g=M_s P e^{-S},  \label{eq:g}
\end{equation}
where $M_s=1/\sqrt{\alpha'}$ is the string mass scale and
$S=\operatorname{Re}S_E^{\mathrm{cl}}$ is the real part of the
classical instanton action. The dimensionless prefactor $P$ collects the two disk amplitudes, the
one-loop fluctuation determinant and the factors required to normalize the
matter fields canonically. We use $P=1$ as a numerical reference and give
the full expression for $P$ in Appendix~\ref{app:prefactor}.

\section{Instanton action and geometric dependence}

\label{sec:e3-action}

Suppose that the E3 wraps a compact holomorphic divisor $D$ once.
This divisor is a complex surface of real dimension four in the
six-dimensional internal space. At leading order in $\alpha'$, for
a constant dilaton, negligible warping and vanishing gauge-invariant
flux on the E3, the real part of its classical action is given by the
Euclidean Dirac--Born--Infeld (DBI) action~\cite{PolchinskiBook,Bianchi2011}.
Writing $h_{ab}$ for the string-frame metric induced on $D$, we obtain
\begin{equation}
\begin{aligned}
S \equiv \operatorname{Re} S_E^{\mathrm{cl}}
  &= T_3 \int_D \mathrm{d}^4\xi\,\sqrt{\det h_{ab}} \\
  &= T_3\,\mathrm{Vol}_{\mathrm{str}}(D)
   = \frac{2\pi}{g_s}\,u_D ,
\end{aligned}
\label{eq:e3-suppression}
\end{equation}
where $u_D=\mathrm{Vol}_{\mathrm{str}}(D)/\ell_s^4$ is the wrapped
four-volume in string units. Here $g_s=e^\phi$ is the string coupling
and $T_3=2\pi/(g_s\ell_s^4)$ is the D3-brane tension in the convention
$\ell_s=2\pi\sqrt{\alpha'}$~\cite{SvrcekWitten2006}. The integral of
the Ramond--Ramond four-form $C_4$ over $D$ contributes a phase to
the instanton amplitude~\cite{GrimmLouis2004}. For the single-instanton
contribution considered here, the magnitude of the classical weight
is therefore $e^{-S}$. At weak string coupling, even a wrapped
four-volume of a few string units can thus give a large action and
an exponentially small mixing.

For a single dominant instanton and $P>0$, Eq.~\eqref{eq:g} gives $%
\ln(M_s/g)=S-\ln P$. The E3 action therefore accounts for most of the
suppression of $g$ relative to the string scale when $|\ln P|\ll S$. The
disk amplitudes in Fig.~\ref{fig:charged-disks} can themselves be
exponentially small: a disk of string-frame area $A$ can contribute a factor 
$e^{-A/(2\pi\alpha^{\prime })}$~\cite{BCKW,CRW,CIM}. The local brane
configuration does not fix these amplitudes, so we retain the full prefactor 
$P$ in the estimate below.

\section{A flat-torus benchmark}

\label{sec:benchmark}

To estimate the scale $M_s e^{-S}$ entering the elementary coupling
$g=M_s P e^{-S}$, we introduce a simple geometric benchmark in which both
the classical instanton action and the string scale can be related
to a single geometric parameter. We consider a flat internal 
space given by a product of three square two-tori $(\mathbb{T}^2)^3$, 
each with side $2\pi R$ and dimensionless area $v=(2\pi R)^2/\ell_s^2=R^2/\alpha^{\prime}$, where 
$R$ fixes the compactification scale.

We take the E3 to wrap the first and third two-tori and to be
localized at a point $p_2$ on the second. The wrapped holomorphic
divisor is therefore
$D=\mathbb{T}^2_1\times\{p_2\}\times\mathbb{T}^2_3\cong\mathbb{T}^4$. Its 
dimensionless four-volume is $u_D=v^2$, while the total dimensionless six-volume 
entering the gravitational action is $\mathcal{V}=v^3$.

The generation of $Q_+\widetilde{Q}_-$ is subject to two independent
zero-mode constraints. First, the toroidal divisor $D$ admits additional
neutral fermionic zero modes. These must be projected out, lifted, or
appropriately saturated for the instanton to contribute to the
bilinear~\cite{Witten1996,Bianchi2011,BCKW}. Second, for D3-branes
at smooth points of $D$, the charged E3--D3 zero modes of the minimal
configuration occur in vector-like pairs. The instanton factor is
neutral under the relative D3 $U(1)$, while $Q_+\widetilde{Q}_-$ is
charged. This selection rule therefore forbids the isolated bilinear
even if the neutral zero-mode constraint is satisfied~\cite{Sarrazin2026}.

A compact realization of the mixing must satisfy the neutral zero-mode
constraint and supply the instanton charge needed to compensate that
of the bilinear, while preserving the two distinct matter sectors on
the separated D3-branes~\cite{Sarrazin2026}. Such a realization may
modify the internal volumes and the prefactor $P$. Gauge-invariant
flux on the E3 and curvature corrections may also affect the instanton
action. Consequently, in what follows, we use the flat-torus volumes given above to
estimate $M_s e^{-S}$ solely as a reference scale for the mixing.

Assuming a constant dilaton and neglecting warping, the 
gravitational action allows us to relate the reduced Planck 
mass $\overline{M}_{\mathrm{Pl}}=(8\pi G_N)^{-1/2}$ to 
the total internal volume~\cite{SvrcekWitten2006},
\begin{equation}
\overline{M}_{\mathrm{Pl}}^2 =\frac{4\pi\mathcal{V}}{g_s^2\ell_s^2}.
\label{eq:planck-volume}
\end{equation}
Then, once $v$ and $g_{s}$ are specified, the value of the Planck mass, 
as required by the observed strength of gravity, fixes the string scale 
$M_{s}$ through the total internal volume $\mathcal{V}=v^{3}$,
while the four-volume $u_{D}=v^{2}$ wrapped by the E3 fixes its action $S$.
Using Eqs.~\eqref{eq:planck-volume} and~\eqref{eq:e3-suppression}, we can write
\begin{equation}
M_{s}=\frac{\sqrt{\pi }\,g_{s}\overline{M}_{\mathrm{Pl}}}{v^{3/2}},\text{
and }S=\frac{2\pi v^{2}}{g_{s}}.  \label{eq:torus-mass-action}
\end{equation}
Together these relations determine $g/P=M_s e^{-S}$ in natural units.
Figure~\ref{fig:constraints} shows the corresponding values in
$\mathrm{m}^{-1}$ across the $(v,g_s)$ plane for comparison with the 
experimental constraints discussed in Sec.~\ref{sec:neutrons}. In the following, we use $v$ 
and $g_s$ as independent benchmark inputs, though 
determining them together would require a stabilized compactification.

At fixed $g_{s}$, increasing the torus area lowers $M_{s}$ and increases $S$,
so the mixing is further suppressed by the exponential factor.

The lightest Kaluza--Klein excitation of a massless bulk field has mass $M_{\mathrm{KK}%
}=1/R=M_s/\sqrt{v}$. This gives the energy scale for direct production of
such excitations, while neutron regeneration could probe the same geometry
indirectly through the mixing coupling.

To illustrate the amplitude of the mixing, we evaluate it at one point in the $%
(v,g_s)$ plane. We take $v=2$, so
that the E3 wraps a dimensionless four-volume $u_D=4$. The corresponding
radius, $R=\sqrt{2\alpha^{\prime }}$, is $\sqrt2$ times the self-dual radius $R=\sqrt{\alpha^{\prime }}$ of T-duality~\cite%
{PolchinskiBook}. For the string coupling we take $g_s=0.29$, a perturbative
value realized in the flux vacuum of Ref.~\cite{CicoliFlux}.
Using the reduced Planck mass $\overline{M}_{\mathrm{Pl}}\simeq2.4%
\times10^{18}\,\mathrm{GeV}$, we obtain $S\simeq87$, $M_s\simeq4%
\times10^{17}\,\mathrm{GeV}$ and $M_{\mathrm{KK}}\simeq3\times10^{17}\,%
\mathrm{GeV}$. Both mass scales thus lie above the GUT scale. Evaluating $%
M_s P e^{-S}$ at this benchmark gives 
\begin{equation}
g \simeq P\times10^{-20}\,\mathrm{GeV} \simeq P\times5\times10^{-5}\,\mathrm{%
m}^{-1},  \label{eq:benchmark}
\end{equation}
where the second form follows from dividing by $\hbar c\approx1.973\times
10^{-16}\,\mathrm{GeV\,m}$.

The present estimate is nevertheless highly sensitive to the underlying 
geometric and string parameters. At fixed $g_s$, $P$ and $%
\overline{M}_{\mathrm{Pl}}$, the logarithmic slope is $d\ln g/d\ln v=-2S-3/2$%
. Near $v=2$, increasing the area by about $1.3\%$ therefore reduces the
coupling by a factor of ten. At $g_s=0.29$, for example, increasing $v$ from $1.9$ to $2.1$
reduces $g/P$ from about $0.26\,\mathrm{m}^{-1}$ to
$6.7\times10^{-9}\,\mathrm{m}^{-1}$. Similarly, at fixed $v$, $P$ and $\overline{M}_{\mathrm{Pl}}$, the 
logarithmic slope is $d\ln g/d\ln g_s=S+1$, so that a relative variation of $g_s$ 
of about $2.6\%$ changes the coupling by approximately one order of magnitude 
near the reference benchmark.
Of course, a full prediction for $g$ would require determining the wrapped volume,
the string coupling and the prefactor in a single stabilized
compactification. The benchmark nevertheless allows us to ask whether
the resulting coupling could be large enough to probe in neutron
regeneration experiments as discussed in Sec.~\ref{sec:neutrons}.

\section{Connection to neutron experiments}
\label{sec:neutrons}

\begin{figure}[tb]
\centering
\includegraphics[width=1.0\columnwidth]{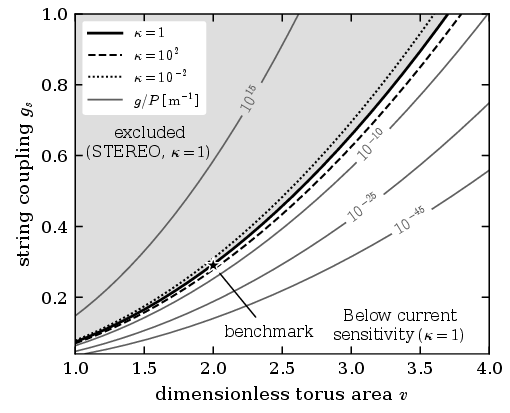}
\caption{Parameter space $(v,g_s)$ of the flat-torus benchmark, where 
$v$ is the dimensionless area of each two-torus and $g_s$ is the string 
coupling. The left edge, $v=1$, corresponds to the self-dual radius 
$R=\sqrt{\alpha^{\prime}}$. Thin gray curves are contours of constant $g/P=M_s e^{-S}/(\hbar c)$,
with labels in $\mathrm{m}^{-1}$. At each point in the $(v,g_s)$ plane,
$M_s$ is fixed by the observed strength of gravity. The shaded 
region is excluded by STEREO for $\kappa=1$. The dashed and dotted curves 
show the corresponding exclusion boundaries for $\kappa=10^2$ and $10^{-2}$, 
respectively. The star marks the reference benchmark $(v,g_s)=(2,0.29)$.}
\label{fig:constraints}
\end{figure}

In this section, we compare our estimates with current experimental constraints on 
neutron--hidden neutron mixing in two-brane models.

The coupling $g$ in Eq.~\eqref{eq:benchmark} multiplies an elementary
D3--D7 fermion bilinear. To compare it with neutron regeneration
data, we need to relate it to the neutron--hidden neutron coupling $g_n$. In a quark
embedding, $g$ would contribute to a quark--hidden quark coupling $g_q$. The constituent-quark 
model of Ref.~\cite{Stasser2019} gives the following relation (see Eq.~(27) therein)
\begin{equation}
g_{n}\widehat{\boldsymbol{\mu}}_{n}
=\sum_{q\in udd}g_{q}\widehat{\boldsymbol{\mu}}_{q},
\text{ and }
\widehat{\boldsymbol{\mu}}_{n}
=\sum_{q\in udd}\widehat{\boldsymbol{\mu}}_{q},
\label{eq:constituent-matching}
\end{equation}
where the quark magnetic-moment operators
$\widehat{\boldsymbol{\mu}}_{q}$ are projected onto the
neutron spin states to obtain the neutron magnetic-moment
operator $\widehat{\boldsymbol{\mu}}_{n}$.
Assuming equal up- and down-quark couplings, the common
coupling factors out of the sum, giving
$g_n=g_u=g_d$~\cite{Stasser2019}. For the comparison below,
we take this common value to be the elementary coupling $g$.
Deriving $g_{n}$ in the string model would require a
color-consistent quark operator and its matrix element
between visible and hidden neutron states, a task beyond
the scope of the present study, which focuses on
order-of-magnitude estimates.

The STEREO experiment sets an upper limit $p<3.1\times10^{-11}$ at $95\%$ confidence on the
probability for a neutron to convert into a hidden state~\cite{STEREO2022}. 
The comparison assumes that the compactification supports a sufficiently
light non-uniform D7 gauge mode~\cite{Sarrazin2026} and that its relative connection has the
astrophysical magnitude adopted here. Under our reference assumptions,\footnote{%
For the comparison, we adopt the effective neutron
mixing amplitude $|\varepsilon_n|=|g_n\mu_n|A_{\mathrm{eff}}$ and use
$p\simeq 2|\varepsilon_n/\Delta E|^2$~\cite{STEREO2022}.
At $|\Delta E|=2\,\mathrm{keV}$, STEREO quotes an upper limit of
$7.9\,\mathrm{meV}$ on $|\varepsilon_n|$~\cite{STEREO2022}.
For the relative vector potential defined by Wilson transport in
Ref.~\cite{Sarrazin2026}, we adopt $A_{\mathrm{eff}}=10^9\,\mathrm{T\,m}$
as a reference value motivated by earlier two-brane
estimates~\cite{Sarrazin2015,Stasser2019}.}
this gives the neutron coupling limit
\begin{equation}
g_n < 1.3\times10^{-4}\,\mathrm{m}^{-1}.  \label{eq:stereo-g}
\end{equation}
For $P=1$ and $g_n=g$, the benchmark gives
$g_n\simeq5.2\times10^{-5}\,\mathrm{m}^{-1}$ (see
Eq.~\eqref{eq:benchmark}), about a factor of $2.5$ below
the reference STEREO limit in Eq.~\eqref{eq:stereo-g}.
To extend this comparison beyond the reference assumptions,
we introduce the dimensionless factor $\kappa$, which combines the instanton
prefactor $P$, the ratio $g_n/g$, and the dependence on $A_{\mathrm{eff}}$ and $|\Delta E|$
\begin{equation}
\kappa=P\left|\frac{g_n}{g}\right|
\frac{A_{\mathrm{eff}}}{10^9\,\mathrm{T\,m}}
\frac{2\,\mathrm{keV}}{|\Delta E|}.
\label{eq:kappa}
\end{equation}
The reference assumptions give $\kappa=1$. Using the same
conversion to inverse metres as in Eq.~\eqref{eq:benchmark},
the STEREO constraint becomes
\begin{equation}
\kappa\,\frac{M_s e^{-S}}{\hbar c}
< 1.3\times10^{-4}\,\mathrm{m}^{-1}.
\label{eq:constraint}
\end{equation}
The thin gray curves in Fig.~\ref{fig:constraints} show contours
of constant $g/P=M_s e^{-S}/(\hbar c)$ in the $(v,g_s)$ plane. For 
each value of $\kappa$, the exclusion boundary is the contour
along which the upper bound in Eq.~\eqref{eq:constraint} is reached. For $\kappa=1$,
this boundary closely follows a contour of constant instanton
action, $S\simeq86$. At $g_s=0.29$, the benchmark $v=2$ lies
just outside the excluded region, while $v=1.9$ lies inside it.
At the same $g_s$, increasing $\kappa$ from $10^{-2}$ to $10^2$
shifts the boundary from $v\simeq1.94$ to $v\simeq2.04$.
The shift in $v$ is small because the coupling depends
exponentially on the instanton action.

As illustrated in Fig.~\ref{fig:constraints}, comparable instanton suppressions 
can be obtained for continuous families of values of $v$ and $g_s$, approximately 
following contours of constant instanton action. Interestingly, in the present geometry, 
these contours are also contours of constant compactification scale, 
since $M_{\mathrm{KK}}=2\pi^{3/2}\overline{M}_{\mathrm{Pl}}/S$. At $g_s=0.29$ and $\kappa=1$, the STEREO sensitivity boundary
corresponds to $M_{\mathrm{KK}}\simeq3.1\times10^{17}\,\mathrm{GeV}$.

Although the strong sensitivity of $g$ to $v$ and $g_s$ can drive the coupling 
far beyond the reach of foreseeable experiments, the present analysis also shows 
that experimentally accessible values need not require extreme values of the 
underlying string parameters. Under the assumptions of the benchmark, low-energy 
neutron experiments may thus probe interbrane physics associated with 
compactification scales far beyond the reach of particle accelerators.

\section{Conclusion}

Low-energy neutron experiments and string physics near the Planck scale seem a priori 
disconnected. This work illustrates how, in a many-brane universe, they need not be. Earlier 
estimates of the interbrane coupling $g$ in braneworld models outside string theory reached a 
similar conclusion~\cite{Stasser2019,Stasser2020}. Here, we extend this approach to the Type IIB model introduced in
Ref.~\cite{Sarrazin2026}, in which the four-volume wrapped by an E3
instanton controls the exponential suppression of the coupling.
Although the estimated coupling $g$ is highly sensitive to the torus area
and the string coupling, it can be within experimental reach for
moderate values of both parameters. Under our reference assumptions,
a tenfold improvement over the STEREO limit on the neutron conversion
probability~\cite{STEREO2022} would suffice to probe the flat-torus
benchmark, even though its compactification scale lies above the GUT
scale.
Turning this estimate into a full prediction would require a
compactification that generates the mixing term and fixes its magnitude,
together with a calculation of the corresponding neutron matrix element.
These are challenging steps, but the prospect that neutron regeneration
experiments could probe the resulting coupling provides a concrete
motivation for pursuing the research program outlined
in Ref.~\cite{Sarrazin2026}.

\section*{Declaration of AI assistance}
During manuscript preparation, the author used OpenAI's
ChatGPT (GPT-6.2) as an assistive tool for English language
editing, literature cross-checking, reviewing the consistency
of the presentation, and providing technical assistance with
Python plotting code.

The use of AI was limited to these assistive purposes.
All references, suggested revisions, and code modifications
were independently reviewed and validated by the author.
The author takes full responsibility for the scientific
content and conclusions of the manuscript.

\section*{Funding} 
The author declares that no funds, grants, or other support
were received during the preparation of this manuscript.

\section*{Data Availability Statement}
This manuscript has no associated data.
This work is purely theoretical and analytical in nature. No experimental 
or numerical datasets were generated or analysed during the 
present study. Consequently, there are no research data to deposit.

\section*{Code Availability Statement}
This manuscript has no associated code/software.
The Python script used to generate Figure~\ref{fig:constraints} serves 
solely to visualize the equations explicitly given in the text, relying 
exclusively on standard numerical and plotting routines. Its inclusion 
is therefore not necessary for assessing the validity or reproducibility of the analytical results.

\appendix

\section{Normalization of the instanton-induced coupling}
\label{app:prefactor}

For a single dominant instanton $E$, the multiplying coefficient of $Q_+\widetilde{Q}_-$
in the superpotential is~\cite{Sarrazin2026}  
\begin{equation}
\mu _{+-}^{\mathrm{hol}}=M_{s}Z_{E}^{\mathrm{1\mbox{-}loop}%
}c_{+}c_{-}e^{-S_{E}^{\mathrm{cl}}}.  \label{eq:holomorphic}
\end{equation}%
Here $M_s=1/\sqrt{\alpha'}$ is the string mass scale, with $\alpha
^{\prime }$ related to the fundamental string tension by $T=1/(2\pi \alpha
^{\prime })$. The factor $Z_{E}^{\mathrm{1\mbox{-}loop}}$ is the fluctuation
prefactor with zero modes removed. After canonical normalization, a field
rephasing makes the physical chiral coefficient $\mu_{+-}$ real and
positive. For a single chiral mixing term and negligible off-diagonal
kinetic mixing, the pseudoscalar coupling is $g=\mu_{+-}/2$~\cite%
{Sarrazin2026}. Thus the prefactor $P$ in Eq.~\eqref{eq:g} includes the
factor of $1/2$ and reads 
\begin{equation}
P=\left. \frac{e^{K_{0}/(2\overline{M}_{\mathrm{Pl}}^{2})}}{2\sqrt{Z_{+}Z_{%
\widetilde{-}}}}\left\vert Z_{E}^{\mathrm{1\mbox{-}loop}}c_{+}c_{-}\right%
\vert \right\vert _{\mathrm{vac}}.  \label{eq:physical-prefactor}
\end{equation}%
The normalization assumes diagonal matter kinetic terms and negligible
additional mass contributions~\cite{BCKW,KaplunovskyLouis1993}. Here $K_{0}$
is the moduli K\"{a}hler potential at vanishing matter fields, $Z_{+}$ and $%
Z_{\widetilde{-}}$ are the kinetic coefficients of $Q_{+}$ and $\widetilde{Q}%
_{-}$, and $\overline{M}_{\mathrm{Pl}}$ is the reduced Planck mass. The
matter fields have mass dimension one and $K_{0}$ has mass dimension two.
All factors refer to the same vacuum and holomorphic conventions.

\end{document}